\documentclass[11pt,a4paper]{article}
\usepackage[margin=30mm]{geometry}
\usepackage{amsmath,amssymb,amsthm,microtype}
\usepackage[hidelinks]{hyperref}
\hypersetup{pdftitle={Erd\H{o}s--R\'enyi Random Graphs Are Near-Optimal Induced-Universal Graphs for Bounded-Degree Graphs},pdfauthor={Noy Rotbart}}
\newtheorem{theorem}{Theorem}
\newtheorem{lemma}[theorem]{Lemma}
\newtheorem{corollary}[theorem]{Corollary}
\DeclareMathOperator{\Aut}{Aut}
\newcommand{\GD}{\mathcal G_D}
\newcommand{\E}{\mathbb E}
\newcommand{\abs}[1]{\lvert#1\rvert}
\newcommand{\bin}[2]{\binom{#1}{#2}}
\title{\vspace{-2em}Erd\H{o}s--R\'enyi Random Graphs Are Near-Optimal\\Induced-Universal Graphs for Bounded-Degree Graphs}
\author{Noy Rotbart\\[-2pt]\small Churney, Copenhagen, Denmark\\[-2pt]\small\texttt{noy@churney.io}}
\date{\vspace{-2em}}
\begin{document}
\maketitle
\begin{abstract}
We give, to our knowledge, the first adjacency labeling scheme for graphs
of maximum degree at most $D$ that matches the information-theoretic lower
bound within $O(\log n)$ bits for every $D$.
The scheme is simple: take an Erd\H{o}s--R\'enyi random graph with
edge probability $p=\min\{D/n,1/2\}$ and use its vertex names as labels. With high probability, $n^{O(1)}2^{nH_2(p)/2}$ vertices suffice
to contain every such graph on $n$ vertices as an induced subgraph.
For $12\ln n\le D\le n/2$, we reduce the polynomial factor to $O(D)$.
A union of cliques shows that this factor is optimal up to a constant
in this random graph model whenever $D+1$ divides $n$.
\end{abstract}

\section{Introduction}
Let $\GD$ be the family of graphs on $[n]$ of maximum degree at most $D$.
A graph $U$ is \emph{induced-universal} for $\GD$ if it contains every
member as an induced subgraph. Fix one such $U$. To label a graph in
$\GD$, give each vertex the name of its image in $U$. The decoder reads
one entry of the adjacency matrix of $U$. Conversely, a decoder on distinct
$b$-bit labels gives such a host on at most $2^b$ vertices~\cite{knr}.

Write $\log=\log_2$ and let $H_2$ denote binary entropy. Put
\[
 p=\min\{D/n,1/2\},\qquad B=2^{nH_2(p)/2}=p^{-D/2}(1-p)^{-(n-D)/2}.
\]
On $n$ prescribed vertices of $G(N,p)$, a fixed graph with $Dn/2$ edges
appears with probability $B^{-n}(1-p)^{-n/2}$. Since $p\le1-p$, every
member of $\GD$ is at least as likely. So $B$ is the natural scale for
the size of the host.

\begin{theorem}\label{main}
Let $n$ be sufficiently large and $1\le D<n$. With probability
$1-\exp(-\Omega(n^2))$, $G(N,p)$ is induced-universal for $\GD$ if
\[
               N\ge100B\max\{D,\,n^3e^{-pn/4}\}.
\]
In particular, $100n^3B$ vertices suffice for every $D$, and $100DB$
suffice for $D\ge12\ln n$, rounding up.
If $D\le n/2$, $D+1\mid n$ and $N\le DB/(2e\sqrt2)$, the probability
of induced universality is at most $2^{-n}$.
\end{theorem}

Thus $\log B+3\log n+O(1)$ bits suffice, improving to
$\log B+\log D+O(1)$ for $D\ge12\ln n$. The counting lower bound is
$\log B-O(\log n)$ (Section~\ref{end}). The scheme is existential.

\paragraph{Previous work.}
Alon and Nenadov~\cite{an} obtained $\Theta_D(n^{D/2})$ vertices for fixed
$D\ge2$. For $2\le D\le n/2$, Abrahamsen et al.~\cite{aa} gave
$\log B+O(\sqrt{D\log D}\log(n/D)+\log n)$ bits.
At $p=1/2$, Alon~\cite{alon} determined the asymptotic threshold for
induced universality for all graphs. Our concern is how to exploit a
degree bound as $p$ decreases.

\newpage
\section{Overlaps and automorphisms}
Consider two injections of a fixed graph $G\in\GD$ into $G(N,p)$.
Suppose their images share $s$ vertices. Both injections can succeed only
if they prescribe the same graph $H$ on these vertices. When they agree,
we have counted the requirements inside $H$ twice. The correction factor
is the reciprocal of the probability of seeing $H$,
\[
 F(H)=p^{-e(H)}(1-p)^{e(H)-\bin{s}{2}}.
\]
For two fixed $s$-subsets of $V(G)$, the number of ways to identify them
is either zero or $\abs{\Aut(H)}$. So the quantity we need to bound is
$\abs{\Aut(H)}F(H)$.

Put $a(H)=Ds/2-e(H)$ and $\rho=p/(1-p)\le1$. Rearranging gives
\begin{equation}\label{identity}
 F(H)=B^s(1-p)^{s(n-s+1)/2}\rho^{a(H)}.
\end{equation}
It is tempting to discard the last factor since $a(H)\ge0$. We keep
it, because it bounds the cost of symmetry in terms of $D$. In a
connected overlap, once one vertex is mapped, each neighbor has at most
$D$ possible images. The difficulty is that every component has a root
that may go anywhere. Small components pay for their root through
their degree deficit $a$.

\begin{lemma}\label{sym}
For $D\ge 2\ln n$, every graph $H$ on $s\le n$
vertices of maximum degree at most $D$ satisfies
\[
                  \abs{\Aut(H)}\,\rho^{a(H)}\le (2D)^s.
\]
\end{lemma}
\begin{proof}
In each connected component $C$, choose a root and a spanning tree.
An automorphism has at most $n$ choices for the image of the root and at
most $D$ choices for each subsequent vertex, once its parent has been mapped.
This also counts automorphisms that permute components.

Only the root is expensive. If $C$ has $r>D$ vertices, then
$2^r>2^{2\ln n}\ge n$, so the root's factor $n$ is absorbed by a factor~$2$
per vertex. If $r\le D$, every vertex of $C$ has degree at most $r-1$, and
\[
 a(C)\ge r(D-r+1)/2\ge D/2\ge1.
\]
In this case the last factor in~\eqref{identity} pays for the root directly,
\[
                   n\rho^{a(C)}\le n\rho=\frac{np}{1-p}\le2D.
\]
In either case $nD^{r-1}\rho^{a(C)}\le(2D)^r$.
Multiply over components, using $a(H)=\sum_C a(C)$.
\end{proof}

\paragraph{Why cliques are extremal.}
A component $K_{D+1}$ has all possible permutations and no degree deficit.
For $D\le n/2$ with $D+1\mid n$, take $G$ to be the union of $n/(D+1)$ such cliques.
Then $\abs{\Aut(G)}\ge((D+1)!)^{n/(D+1)}\ge(D/e)^n$.
Dividing the expected number of induced embeddings by $\abs{\Aut(G)}$,
we find that the expected number of distinct copies is at most
\[
 \frac{N^n B^{-n}(1-p)^{-n/2}}{(D/e)^n}
 \le \left(\frac{e\sqrt2\,N}{DB}\right)^n.
\]
This proves the lower bound in Theorem~\ref{main} by Markov's inequality.

\newpage
\section{Proof of Theorem~\ref{main}}\label{proof}
Fix $G\in\GD$. For each injection $f:[n]\to[N]$, let $I_f$ indicate
that $f$ is an induced embedding into $G(N,p)$. Join distinct injections
$f\sim g$ when their images share at least two vertices. This is a dependency
graph: $I_f$ is determined by the edges inside the image of $f$, and no
such edge lies inside the image of an injection not adjacent to $f$.

Write $X=\sum_f I_f$, $\mu=\E X$,
$\delta=\max_f\sum_{g\sim f}\E I_g$ and
$\Delta=\frac12\sum_f\sum_{g\sim f}\E[I_f I_g]$.
Janson's form of Suen's inequality~\cite[Theorem 3]{janson} gives
\[
 \Pr(X=0)\le\exp\left(-\min\left\{
 \frac{\mu}{2},\frac{\mu}{6\delta},\frac{\mu^2}{8\Delta}\right\}\right).
\]
Assume $N\ge100\max\{B,n^3\}$. This holds in Theorem~\ref{main} since
$H_2(p)\ge 2p$ by concavity, so $Be^{-pn/4}\ge1$.
For $s\le n$ the falling factorial satisfies $(N)_s\ge N^s/2$.
Each injection succeeds with probability $q=1/F(G)\ge B^{-n}$, so
\[
 \mu=(N)_n q\ge100^n/2,\qquad
 \frac{\delta}{\mu}\le\bin n2\frac{(n)_2}{(N)_2}\le\frac{n^4}{N^2}.
\]
The second bound counts the chance that a uniform injection hits some
pair of vertices in a fixed image.

\paragraph{Counting the overlaps.}
Fix $f$ and choose the two preimages of the overlap in $\bin ns^2$ ways.
For each isomorphism between them, a uniform $g$ realizes the prescribed
$s$ matches with probability $1/(N)_s$. Requiring the overlap to be exact
can only decrease this probability. For an exact compatible overlap $H$,
$\E[I_f I_g]=q^2 F(H)$. Hence
\begin{equation}\label{sum}
 \frac{2\Delta}{\mu^2}\le\sum_{s=2}^n T_s,\qquad
 T_s=\frac{\bin ns^2}{(N)_s}
 \max_{\substack{H\text{ induced in }G\\|V(H)|=s}}\abs{\Aut(H)}F(H).
\end{equation}
The term $s=n$ includes distinct injections with the same image.

\paragraph{Summing the overlaps.}
For $s\le n/2$, count all $s!$ permutations. By~\eqref{identity},
$\rho^{a(H)}\le1$ and $(1-p)^{s(n-s+1)/2}\le e^{-pns/4}$, so
\[
 T_s\le 2\left(\frac{n^2Be^{-pn/4}}{N}\right)^s
 \le \frac{2}{(100n)^s},
\]
where we used $\bin ns^2s!\le n^{2s}$. This explains the second term
in the maximum in Theorem~\ref{main}.

For $s>n/2$, we have $\bin ns^2\le4^n\le16^s$.
If $D\ge2\ln n$, Lemma~\ref{sym} and $N\ge100DB$ give
$T_s\le2(32/100)^s$. For $D<2\ln n$ we can use $s!\le n^s$
instead, since then $N\ge100n^{5/2}B$.

Thus $\sum_s T_s\le 1/(1000n^2)$ for large $n$, so
$\mu^2/(8\Delta)\ge250n^2$. Together with the bounds on $\mu$ and
$\delta/\mu$, each of the three terms in Suen's inequality is at least $n^2$.
A union bound over at most $2^{\bin n2}$ graphs gives failure probability
at most $2^{\bin n2}e^{-n^2}$, proving Theorem~\ref{main}.\hfill$\square$

\newpage
\section{Consequences for labeling}\label{end}
\paragraph{When a constant factor suffices.}
The factor $D$ in Theorem~\ref{main} is needed only for overlaps on
nearly all of $G$. On smaller overlaps we can afford to count every
permutation. So if large induced subgraphs of $G$ have few automorphisms,
a host on $\lceil100B\rceil$ vertices suffices, and labels of
$\log B+O(1)$ bits.

\begin{corollary}\label{rigid}
Let $20\ln n\le D\le n/2$ and let $k=\lceil 2n\ln(2n)/D\rceil$.
With probability $1-\exp(-\Omega(n^3))$, the graph $G(\lceil100B\rceil,p)$
contains every $G\in\GD$ for which each induced subgraph on more than
$n-k$ vertices has at most $2^n$ automorphisms.
\end{corollary}
\begin{proof}
Use~\eqref{sum} with $N=\lceil100B\rceil$.
Since $B\ge2^{D/2}\ge n^6$, the estimates for $\mu$ and $\delta$ still
apply. For $s\le n/2$, the first overlap estimate gives
$T_s\le2(n^2e^{-D/4}/100)^s\le2(100n^3)^{-s}$.

For $s>n/2$, use $\bin ns^2\le4^n\le16^s$. If $n-s\ge k$, then
$n^s\exp(-Ds(n-s)/(2n))\le2^{-s}$. Otherwise the hypothesis gives
$\abs{\Aut(H)}\le2^n\le4^s$. In either case $T_s\le2(64/100)^s$.
Thus $\sum_s T_s=O(n^{-4})$, enough for the same union bound.
\end{proof}

\paragraph{The counting lower bound.}
We include a short proof that $\log B-O(\log n)$ bits are necessary
for all $D$. Put $M=\bin n2$ and $m=\lfloor pM\rfloor$.
Among graphs with $m$ edges, a most frequent labeled degree sequence
can be chosen with all degrees differing by at most one.
Indeed, if two degrees differ by at least two, transfer one unit from
the larger to the smaller. To see that the count cannot decrease, fix
the graph off the two vertices, their mutual adjacency, and the number
of neighbors each remaining vertex has in the pair. The vertices with
exactly one such neighbor can be assigned to either side. Balancing the
two sides moves the corresponding binomial coefficient toward its maximum.
Iterate until the degrees differ by at most one.

Since $2m/n\le D$, this balanced sequence has maximum degree at most $D$.
There are at most $n^n$ sequences, so Stirling's formula gives
$\abs{\GD}\ge\bin M m/n^n=2^{n\log B-O(n\log n)}$.
A decoder with $b$-bit labels represents at most $2^{bn}$ labeled graphs.
Taking logarithms and dividing by $n$ proves the claim.

\paragraph{What remains open.}
The clique obstruction concerns $G(N,p)$. Can one construct a host on
$O(B)$ vertices for every $2\le D\le n/2$?

\paragraph{Acknowledgments.}
The author used Google Gemini in preparing the first version and OpenAI
ChatGPT in developing the strengthened bound and drafting this revision.

\end{document}